\documentclass[11pt]{article}

\usepackage{indentfirst}
\usepackage{booktabs}
\usepackage{graphicx}
\date{}

\usepackage{cleveref}
\usepackage{longtable}
\usepackage{circledsteps} 
\usepackage{enumitem}
\usepackage{amssymb} %
\usepackage{circledsteps} 
\usepackage[table]{xcolor}

\crefname{figure}{Fig.}{Figs.}
\Crefname{section}{Sec.}{Secs.}
\crefname{section}{Section}{Sections}
\crefname{table}{Table}{Tables}
\Crefname{table}{Tab.}{Tabs.}

\usepackage{soul}
\usepackage{lineno}
\usepackage{makecell}
\usepackage{placeins}
\usepackage{array}
\usepackage{natbib}
\usepackage{newfloat}
\usepackage{caption}
\DeclareFloatingEnvironment[
  fileext=lob,
  listname={List of boxes},
  name=Box,
  placement=htp,
]{myBox}
\usepackage{mdframed}
\mdfsetup{linewidth=1pt}%

\providecommand{\keywords}[1]{\textbf{Keywords:} #1}

\begin{document}

\title{The Responsible XAI Framework: \\Operationalizing Justice Assumptions in the Technical Design and Evaluation of Explainable AI (XAI)}

\author{Weina Jin \and Ghassan Hamarneh}

\maketitle
\begin{abstract}
Providing reasons in human-understandable ways to explain AI model's predictions defines the field of explainable artificial intelligence (XAI). By recognizing the complementary roles of humans and AI in the real-world complex decision-making process, XAI has the potential to provide informed decision support and hold technical sectors accountable. Although explainability is one of the key AI ethics principles, developing XAI techniques responsibly still faces significant barriers due to the power asymmetry between the for-profit sector and users/the public. To address power asymmetry and effectively operationalize explainability and its associated justice assumptions in XAI techniques, we propose the responsible XAI (RX) framework. Built upon the worldview and values of relational ethics and feminist epistemology, the RX framework outlines five basic properties of XAI: its role as a power check, user-centricity, bounded functionality of XAI and its associated AI system, rejectability of the associated AI, and rejectability of the explainability-performance trade-offs. Key technical design and evaluation requirements for XAI techniques are derived from the basic properties and include the following: the design of the explanation form needs to support users' inferential reasoning steps; and the evaluation of XAI includes the efficacy evaluation that ensures AI explanations are truthful to the prediction process and useful for users, as well as a limitation analysis to understand and assess the scopes, weaknesses, failure modes, harms, and risks of XAI techniques. The RX framework provides a systematic support for the responsible technical development of XAI techniques towards scientific rigor and justice.
\end{abstract}

\keywords
Explainable AI; Responsible AI; AI ethics; Human-centered AI; Feminist epistemology; Design justice; Critical technical practice

\section{Introduction: The ineffective operationalization of explainability in XAI}\label{sec:intro}
Interpretable or explainable artificial intelligence (XAI) is a subfield in artificial intelligence/machine learning (AI/ML) research to provide reasons for AI predictions in human-understandable ways~\citep{doshi2017towards}. XAI has gained momentum in recent years, mainly motivated by the fact that the mainstream state-of-the-art AI techniques are black-box models---their prediction-making process from input to output is largely uninterpretable.
This greatly limits the application of AI in complex real-world tasks, such as tasks in healthcare~\citep{sokol_artificial_2025}, education, finance, and law. Merely providing a decision without the underlying rationale is often unacceptable in real-world complex tasks, because these tasks are usually dynamic, ambiguous~\citep{BIRHANE2021100205,birhane_impossibility_2021}, communicative, collaborative, and involve multiple  stakeholders' diverse objectives. The objectives could include the requirement for informed, transparent, and accountable decision making, and for legal and ethical considerations. These characteristics of real-world decision making in deployment settings are fundamentally different from the assumptions in AI model's training and evaluation, which are typically assumed to be conducted in highly abstracted, controlled experimental settings~\citep{berg_patient_1999}. 
XAI is anticipated to mitigate this disparity by recognizing the complementary roles of humans and AI in the real-world complex decision-making process. Specifically, XAI has the potential to provide users with informed decision support to understand the evidence of AI predictions and the the boundaries and error patterns of AI capabilities, empower users to verify, question, and challenge AI predictions to hold technical developers of the AI systems accountable for adverse outcomes~\cite{floridi_ai4peopleethical_2018}, and improve performance of the human-AI team by enabling users to identify potentially uncertain or flawed AI predictions to leverage the strengths of both~\cite{hemmer2021human,JIN2024102751,jin_stop_2024}. Furthermore, explainability is one of the five AI ethics principles that ``enabl[es] the other principles [beneficence, non-maleficence, autonomy, and justice] through intelligibility and accountability''~\cite{floridi_ai4peopleethical_2018}.

Despite the potential benefits of explainability mentioned above, its operationalization is not a straightforward, linear process, and can face the following significant challenges (C1-C4): 
\begin{enumerate}[leftmargin=*,label=\textbf{C\arabic*}]

    \item \label{c:user} \textbf{The XAI development agenda systematically marginalizes the intended non-technical end users and their real-world requirements for explainability.}

Scholars have criticized that the XAI agenda mainly serves technical users' interests, whereas the end-users' purposes that initially motivated the XAI field are relatively marginalized in the XAI technical development agenda \cite{miller_explainable_2017,bhatt_explainable_2020,okolo_explainable_2024,DBLP:journals/corr/abs-2112-01016}. 

    \item \label{c:design}\textbf{``Explainability'', ``interpretability'', or its associated benefits cannot be automatically achieved merely by design specifications or theoretical guarantees.}
    
In a systematic review of XAI evaluation methods~\citep{nauta_anecdotal_2023}, 33\% of the surveyed 312 papers that proposed an XAI technique and have published in prominent\footnote{According to the definition in~\cite{nauta_anecdotal_2023} using A$\star$ ranking in the CORE 2021 rankings. } AI conferences did not evaluate the XAI using rigorous methods including quantitative assessment and/or user study. 

\item \label{c:eval}\textbf{The current XAI evaluation paradigm fails to ensure the scientific and responsible development of XAI.}

A critical examination of a main evaluation criterion of XAI, plausibility, shows that this criterion is unscientific, unethical, and can mislead users into accepting AI's wrong predictions with plausible explanations~\citep{jin_stop_2024}. 
\item \label{c:tradeoff}\textbf{Pushback of the explainability agenda from the ``trade-off'' framing. } 

In the framing of research agendas and algorithmic objectives, explainability is often framed as a ``trade-off'' with prediction performance or efficiency of the AI model~\citep{vilone_notions_2021,breiman_statistical_2001,raz_prediction_2024}. Although this trade-off framing lacks scientific grounds~\citep{rudin_stop_2019,rudin_interpretable_2022,pmlr-v235-rudin24a,rudin_why_2019} and is not inevitable for real-world problems~\citep{avnoon_its_2026} (e.g., there are other ways of framing such that explainability improves task performance~\citep{jin_stop_2024}), still, as a mainstream narrative in the technical community, the trade-off framing creates strong pushback against the actual operationalization of the explainability agenda~\citep{jin_making_2025}. 

\end{enumerate}

Why does a technique motivated by operationalizing ethical values end up with ineffective or even unethical outcomes? Why was an ethical pursuit unnecessarily framed as an inevitable contradiction to some other pursuits? And why did the obviously problematic assumptions and practices not get timely and critical scrutiny and instead get perpetuated in the XAI design and evaluation mainstreams? 
We invite readers to critically inspect these complex and open questions from various perspectives. These questions and the above phenomena indicate that the \textbf{research problem} of this paper---``\textbf{How to design and evaluate XAI techniques responsibly?}''---may be more challenging to achieve than we assume, as having good motivations or intentions may only be a necessary, but not sufficient, condition of good outcomes. 
XAI techniques that merely scratch the surface of responsibility---versus those that genuinely center around the interests and benefits of end users and society---may both be labeled as ``user-centered'' or ``responsible'' XAI, yet their real-world effects on end users and society can be significantly different\footnote{We argue that such ``scratch-the-surface'' responsibility, without critically examining and correcting the root problems and bearing the consequences for the caused harms, mainly serves the goal of reputation management for the research community and technical industry~\cite{hussainAIStillHas2026}, rather than genuinely benefiting end users and the public.}.
Addressing this research problem requires us to have a deep understanding of the underlying root causes and their mechanisms to tackle them accordingly, rather than solely addressing the surface symptoms.

\begin{table}[!t]
    \centering
    \small
    \caption[A checklist summary of the responsible XAI framework]{A checklist summary of the responsible XAI framework. }
    {\renewcommand{\arraystretch}{1.2} 
    \begin{tabular}{p{0.01\linewidth}p{0.9\linewidth}}
    \bottomrule
\rowcolor[gray]{.9}  
\textbf{1.} & \textbf{Basic properties of XAI} \\ \toprule
       $\square$  &  \textbf{P1: Power check.} XAI is to check and shift power from the profit-oriented sector to users and society, especially the marginalized and mostly impacted communities. \\ \hline
       $\square$  & \textbf{P2: User-centred XAI.} XAI should support users' intended goals of using AI explanation and users' reasoning process. \\ \hline
       $\square$  & \textbf{P3: Bounded functionality.} The XAI/AI system has scopes, weaknesses, and limitations, some of which cannot be overcome by technical advances.\\ \hline
       $\square$  & \textbf{P4: Rejectable AI.} The associated AI system of the XAI technique and its data collection are rejectable.\\ \hline     
         $\square$  & \textbf{P5: Trade-off is not inevitable.} Explainability does not inevitably trade off with performance. \\[0.5em]
    \bottomrule
\rowcolor[gray]{.9}  
\textbf{2.} & \textbf{XAI design}: requiring the explanation \textit{form} to be understandable and fully explainable
\\ \toprule
& The explanation form of an XAI technique needs to be able to support each step in users' intuitive inferential reasoning of an AI explanation by providing explanatory information that can fully address the three propositions:\\
$\square$  & \Circled{1} How are the important features $A$ identified from the input instance $X$? \\ \hline
$\square$  & \Circled{2} How is the important features $A$ described and presented in human-understandable forms?\\ \hline
$\square$  & \Circled{3} How is the output prediction $Y$ inferred from the important features $A$? \\[0.5em]
    \bottomrule
\rowcolor[gray]{.9}  
\textbf{3.} & \textbf{XAI evaluation} \\ \toprule
$\square$  & \textbf{XAI algorithmic efficacy}: requiring the explanation \textit{content} to be truthful and useful  \\ \hline

&\hangindent=1.2em $\square$   \textit{Truthfulness} is the primary evaluation objective for XAI. \\ \hline
& \hangindent=1.2em $\square$   \textit{Users' intended purposes} are the secondary evaluation objective for XAI, XAI techniques can be optimized and evaluated for a specific functionality, such as verifying AI prediction, detecting biase from AI prediction, and discovering new knowledge.\\ \hline
$\square$  & \textbf{Limitation analysis} is as important as efficacy evaluation. It includes three components:  \\ \hline
& \hangindent=1.2em $\square$    \textbf{L1}. Systematically identify and assess the scope, limitations, weaknesses, failure modes, negative impacts, and risks of the XAI technique and its coupled AI system. \\ 
& \hspace{1.2em} \hangindent=2.4em $\square$    Quantify the probability of misleading explanations from the AI-XAI system on the given task. \\ \hline
& \hangindent=1.2em $\square$ \textbf{L2}. Disclose technique-specific limitations of the XAI technique and its evaluation methods. \\ 
& \hspace{1.2em} \hangindent=2.4em  $\square$ [When applicable] Declare the limitation of using approximation methods (either computationally or with human subjects) to the gold standard assessment to assess the utility of XAI to users' target task. \\ \hline
& \hangindent=1.2em $\square$ \textbf{L3}. Disclose the intrinsic limits of the XAI technique and its evaluation methods. \\ 
& \hspace{1.2em} \hangindent=2.4em  $\square$    [When applicable] Acknowledge the intrinsic limit of truthfulness evaluation that can only approximate, but not fully access, the underlying prediction process of a complex black-box model. \\ 
\bottomrule
    \end{tabular}}
    \label{tab:checklist}
\end{table}

In this paper, we propose the responsible XAI (RX) framework that aims to address the research problem from the roots. Being responsible means that technical practice should be conducted scientifically and ethically\footnote{As the foundational assumptions in~\cref{sec:foundation}, especially the epistemic justice assumption, reveal, the two pursuits of truth and goodness often align with each other.}, especially for the marginalized and most impacted communities and the planet. The RX framework is proposed to intervene in the root causes of the challenges C1-C4 that prevent the effective operationalization of explainability in XAI research and development, which are the power and political factors that have profoundly shaped the worldviews, values, and agendas of XAI techniques (\cref{sec:diagnose}). The RX framework has three components that outline the general requirements for XAI technical development: the non-technical considerations of XAI (\cref{sec:non-technical}), XAI technical design (\cref{sec:design}), and XAI technical evaluation (\cref{sec:eval}). A checklist summary of the responsible XAI framework is in~\cref{tab:checklist}. 

To the best of our knowledge, none of the existing XAI technical~\cite{nauta_anecdotal_2023,sokol_explainability_2020} or user-centered~\cite{10.1145/3771720,jin2021euca,Wang2019,Miller2017} frameworks have encoded ethics or justice assumptions in XAI\footnote{This can be overlooked as XAI may be assumed to be just and ethical by default, thereby ignoring the challenges and unethical consequences as summarized in~\ref{c:user}-\ref{c:tradeoff}.}. 
The responsible XAI framework provides the first systematic support for the responsible technical development of XAI techniques towards scientific rigor and justice. The framework is grounded in a mutual understanding of XAI techniques, end users, and AI ethics and justice values. 
It turns vague concepts such as ``responsible'', ``trustworthy'', or ``user-centered'' XAI into substantive technical and non-technical requirements, which is a vital step toward enforceable accountability to ensure these claims can be scrutinized.
This work contributes to the XAI and AI ethics communities by supporting and improving scientific, ethical, and responsible practices in XAI technical design and evaluation.

\section{The Responsible XAI (RX) Framework}\label{sec:framework}

The Responsible XAI (RX) framework is to provide both non-technical and technical recommendations for the scientific, responsible, and ethical practices of developing XAI techniques. To do so, it encodes and operationalizes the foundational justice values and assumptions based on relational ethics and feminist epistemology, which prioritize the perspectives and interests of marginalized communities~\cite{BIRHANE2021100205,crasnow_feminist_2024}. The justice values and assumptions of the RX framework are detailed in~\cref{sec:foundation}. The RX framework consists of three components: the basic properties of XAI outlines the non-technical recommendations (\cref{sec:non-technical}), whereas the technical recommendations are presented as the design (\cref{sec:design}) and evaluation specifications (\cref{sec:eval}) of XAI techniques.

\subsection{Basic properties of XAI}\label{sec:non-technical}

The diagnosis in~\cref{sec:diagnose} on ineffective operationalization of explainability shows that the root problem is the entanglement of technical and political factors. The Assumption~\ref{b:coproduce} ``co-production'' shows that technology is shaped by and, in turn, shapes society. Therefore, improving XAI techniques alone cannot fully address the ineffective operationalization of explainability.  
The responsible technical practice of XAI should address the social, political, and technical aspects of the problem. In this subsection, we detail the non-technical considerations of the RX framework that address the roots of the social and political factors by countering unjust power in various ways, summarizing as the basic properties (P1-P5) of an XAI technique.

\begin{enumerate}[wide, labelwidth=!, labelindent=0pt, label=\textbf{P\arabic*}]
\item \label{p:check}\textbf{Power check.} \textit{By aiming to hold AI developers accountable and make AI models transparent, the fundamental goal of XAI is to check and shift power from the profit-oriented technical sector to users, stakeholders, the public, and society, especially to people and communities who are marginalized and/or can be potentially impacted by AI systems and their predictions negatively.}

Rationale for this property is detailed in \cref{sec:diagnose}. \ref{p:check} also indicates the value-ladenness of XAI (\ref{b:value}) relating to the shift in the power structure (\ref{b:power}).
Empowering marginalized communities and the public is ethical and has epistemic benefit (\ref{b: epistemic_injust}) that enables AI explanation to represent more objective knowledge from multiple perspectives including the users' and marginalized communities'. 
Shifting power to and directly serving the interests of the less powerful also implies that the agenda of responsible XAI should be user-centered~\citep{10.7551/mitpress/12186.003.0014} that empowers the powerless rather than the powerful, which is expanded in~\ref{p:user}. 

\item \label{p:user}\textbf{User-centred XAI.} \textit{The AI explanation and its interface, context, and computational system should fully support users' intended goals of using AI explanation and users' reasoning process, especially support users who are marginalized or negatively impacted by AI.}

Shifting power to and empowering users means that XAI should put users' values, interests, purposes, and perspectives in the center of its development. \ref{p:user} aims to correct the current XAI agenda, in which the end-user's purposes are relatively marginalized (see \ref{c:user}). Achieving \ref{p:user} usually needs a co-design process with users~\citep{costanza-chock_design_2023,costanza-chock_design_2020} from the early stage of developing an XAI system. It should be noted that the abstract concept of ``human'' or ``user'' in user/human-centered design can exclude users who are not readily accessible (due to structural inequality) or are not the average or typical user~\citep{costanza-chock_design_2023}, resulting in the consequence that some users are way less powerful in influencing the XAI agenda, even though they are much more in need of XAI to empower them. The agenda of responsible XAI should be aware of this abstraction pitfall~\citep{selbst_fairness_2019}.

The XAI system should create contexts and environments that enable conditions for human reasoning to function optimally and reduce poor performance in reasoning, such as human cognitive biases and laziness. Based on the foundational assumptions~\ref{b:situated} and~\ref{b: epistemic_injust}, we adopt the argumentative theory of reasoning from cognitive science~\citep{mercier_why_2011,mercier_enigma_2019} that utilizes a social, systemic view of explanation and reasoning~\citep{MERCIER2016689}. The argumentative theory regards the function of human reasoning not to improve knowledge and decisions at the individual level, but at the group level via social interaction and argumentation. Poor performance in human reasoning can be due to the lack of argumentative context. Thus, the design of an XAI system should elicit and support users' epistemic vigilance~\citep{sperber_epistemic_2010}, skepticism, and critical thinking, and avoid attributing poor performance of reasoning to users' own character or epistemic capability (which is the fallacy of \ref{b: epistemic_injust} epistemic injustice) rather than the lack of supportive context in the computational system. 
The social view of reasoning rejects the validity of the argument to replace human decision-makers with AI because humans are inferior reasoners,
and justifies the validity of XAI by enabling human-XAI argumentative context for better decisions in social contexts.

\item \label{p:limit}\textbf{Bounded functionality.} \textit{The functionality of XAI techniques and their coupled AI systems have scopes, weaknesses, and limitations, some of which cannot be overcome by more technical advances.}

\ref{p:limit} is derived from Assumptions \ref{b:situated} and \ref{b:nowhere} that argues that all models, including AI and XAI models, have limited representation of the complex phenomena they aim to model (i.e., the common aphorism in statistics, ``All models are wrong, but some are useful.''~\citep{box_science_1976}). Such bounded  representation usually reflects the perspective of model builders who are socially situated (Assumption \ref{b:situated}). Assumptions \ref{b:situated} and \ref{b:nowhere} state the intrinsic limits of models that cannot be overcome by more advanced modeling techniques. 
\ref{p:limit} rejects the hypothesis that technological development can be limitless and acknowledges that understanding the scope and limitations is as important as understanding their strengths in technical development. 
Furthermore, being trustworthy does not mean that an AI or XAI system does not reveal the flaws of the system, but means to transparently disclose the limitations, scope, weaknesses, and flaws of a system to enable trust~\citep{Lewicki1995,mcallister_second_1997}. 

It is noted that AI explanation is an anthropomorphic function~\citep{altmeyer_position_2024} of an AI system that uses computational models of XAI to abstract and simplify the original, rich concept of human explanation\footnote{In the XAI field, enabling XAI techniques to provide reasons for AI predictions is an anthropomorphic framing of XAI, mainly to hold individuals and organizations that develop the AI tools accountable for negative outcomes~\cite{floridi_ai4peopleethical_2018,mercier_enigma_2019}. To ``explain'' or present ``reasons'' does not mean that the AI or XAI techniques are autonomous, have agency, or have intentions to do so like humans. Instead, the AI reasons or explanations are the result of (X)AI model developers' deliberate design choices, such as building interpretable AI models or probing the AI model parameters in particular ways.}. To achieve a satisfactory level of mimicking human explanation, the design and evaluation of XAI should identify and model the key assumptions and properties in human explanations. Otherwise, users can be misled to attribute certain key properties and assumptions of human explanations to AI explanation that, in fact, do not exist in AI explanations. For those key properties and assumptions that are not realized in XAI, the missing functionality should be clearly declared in the XAI system.

\item \label{p:reject}\textbf{Rejectable AI.} \textit{The AI system that is coupled with the XAI technique and its data collection are rejectable.}

\ref{p:reject} is a prerequisite prior to the technical practice of XAI techniques. 
This property is to remind us to be reflective about the precondition of XAI that the to-be-explained AI model or system cannot be regarded as a default and its deployment as inevitable. Rather, as \ref{p:limit} stated, because AI has scope, weaknesses, and limitations, it may not be just or suitable to use for a given task and thus can be rejected by users, stakeholders, the public, and society, especially by people and communities who are marginalized and negatively impacted by AI. \ref{p:reject} provides a mechanism to empower those who are less powerful and incorporate their voices, knowledges, and perspectives into the development of AI. 

It is noted that although \ref{p:reject} seems to be less relevant to XAI, it is important to be included as the basic XAI property, because it equips XAI with its teeth~\citep{resseguier_ai_2020}. Otherwise, the use of responsible XAI can imply that there are already enough ethical and responsible mechanisms in place, which can fix most unethical issues (this actually violates \ref{b:soutionism} Avoiding techno-solutionism). Doing so shifts our attention away from unethical issues that cannot be effectively solved by XAI or other techniques, such as labor exploitation or copyright infringement~\citep{hagendorff_blind_2021}. This is ethics washing for the underlying unethical AI system that the XAI is based on, and allows the root problem of unjust power to evade accountability.

\item \label{p:tradeoff}\textbf{Trade-off is not inevitable.} \textit{Explainability does not inevitably trade off with performance. }

As argued in \ref{c:tradeoff} in the Introduction, the trade-off framing between explainability and performance lacks scientific grounds~\citep{rudin_stop_2019,rudin_interpretable_2022,rudin_why_2019} and there are alternative approaches to achieve both~\citep{pmlr-v235-rudin24a}. 
Therefore, the responsible development of XAI should not take the trade-off framing at face value, and should actively explore solutions that can achieve both. 
From the power check perspective, \ref{p:tradeoff} aims to underline the importance of explainability, and avoid explainability being dismissed due to its power check nature and being a threat to the dominant power. 

\end{enumerate}

\subsection{XAI Design}\label{sec:design}

The basic properties \ref{p:check} and \ref{p:user} outline the general principles to design XAI that enables power check and incorporates end-users' values, purposes, and perspectives. The RX framework provides one possible way to operationalize these principles in the technical design of XAI.

\subsubsection{Explanation form as the structure of AI explanation to support user reasoning} 

As mentioned in \ref{p:limit}, the design of XAI should realize key properties and assumptions in human explanation. Based on discussions in~\cref{sec:argumentative_theory}, we identify the following important assumption that makes AI explanation understandable to users in a given context:

\noindent \textbf{Assumption 1: Understandability.} \textit{For AI explanations to be understandable, the structure and content of AI explanations are assumed to be able to provide necessary information to enable users to complete a succession of intuitive inferential steps in their chain of reasoning from input to prediction in a given context.}

\begin{figure}
    \centering
    \includegraphics[width=0.9\linewidth]{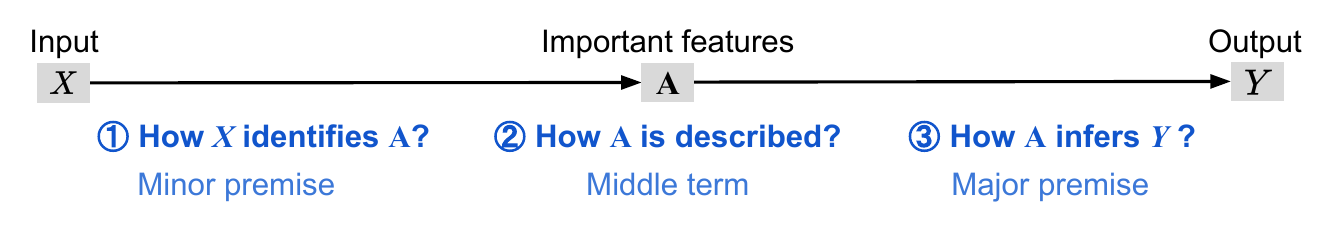}
    \caption[The structure of AI explanation in syllogistic form]{The structure of AI explanation in syllogistic form. }
    \label{fig:form}
\end{figure}

Since users' intuitive inferential steps can vary in different predictions, tasks, and contexts, to make Assumption 1 operationalizable, we use the explanation form as the template that presets necessary information in the structure of AI explanation\footnote{It is noted that we require the \textit{form} or \textit{structure}, not the \textit{content}, of AI explanation to align with the essential information in human reasoning process. This is because if we require the content of AI explanation to align with human explanation, it is the definition of plausibility that has been shown to be unscientific and unethical to optimize or evaluate XAI~\citep{jin_stop_2024}.}. 
Specifically, we use a typical form of deductive reasoning: syllogism.
``A syllogism is a deductive argument in which a conclusion is inferred from two premises.''~\citep{Introduction_to_Logic} 
Based on a previous work that summarizes the major explanation forms in XAI~\cite{jin2021euca}, we notice that different explanation forms all share the common element of important features, which can be the middle term in a syllogism that is shared by major and minor premises. Then we can construct the structure of AI explanation based on the standard form of categorical syllogism, as shown in~\cref{fig:form}.

In~\cref{fig:form}, the explanatory problem ``\textit{Why is the input $X$ predicted as the output $Y$?}'' can be dissected into three propositions \Circled{1}-\Circled{3} to form a deductive argument from input $X$ to prediction $Y$. Among them, the important features $A$ are the middle term that connects the two premises in a syllogism; $A$ is described or represented by proposition \Circled{2}. \Circled{1} is the minor premise that states ``\textit{How are the important features $A$ identified from the input $X$?}'', and \Circled{3} is the major premise that states ``\textit{How is the prediction $Y$ inferred from the important features $A$?}'' 

\cref{fig:form} depicts the formal structure of a deductive argument. Our real-world explanatory communications, however, are rarely expressed in standard logic forms. Usually, the explainer provides ostensive signals (meaning ``signals that express communicative intentions, and hence informative intentions''~\cite{scott-phillips_speaking_2015}) that is relevant enough for the explainee to interpret it, and the explainee has to infer what the explainer wants to convey (i.e., the explainee needs to construct a succession of intuitive inferential steps depicted in~\cref{fig:form} and complete her chain of reasoning) based on the ostensive information, the explainee's knowledge, and the context. 
This is termed ostensive-inferential communication in relevance theory in pragmatics~\citep{Relevance_Communication_and_Cognition}. 
This indicates that the goal of XAI design is to provide enough ostensive information to facilitate users to complete propositions \Circled{1}-\Circled{3}. Any difficulties or ambiguities in user's inference of the propositions will make the chain of reasoning break and not achieve understandability. 
We illustrate it with examples in the next subsection. 

\subsubsection{Examples of applying the structure of AI explanation}

\begin{table}[!h]
    \centering \small
    \caption[Dissecting the structure of explanation of the common explanation forms]{Dissecting the structure of explanation of the common explanation forms. The dissection is based on the specific XAI techniques and their tasks from the provided reference.}
\begin{tabular}{p{0.18\linewidth}|p{0.23\linewidth}|p{0.23\linewidth}|p{0.23\linewidth}}
    \toprule
       \textbf{Explanation form}  & \textbf{Proposition \Circled{1}} 
       
       How $X$ identifies $A$ & \textbf{Proposition \Circled{2}} 
       
       How $A$ is described & \textbf{Proposition \Circled{3}} 
       
       How $A$ infers $Y$\\ \hline
      Feature attribution map (saliency map)~\citep{7780688} & The location of the important features is explicitly identified from the input. & Features are represented as the same format as the input data and their location in the input is highlighted (feature localization). No further descriptions are provided. &  The importance of the feature to the prediction is indicated.\\ \hline

Concept explanation~\citep{Kim} & The concept feature is identified implicitly by their closeness to the latent representation of the examples that represent a concept. & Features are described in a word or short phrase, i.e, a concept. & The importance of the concept feature to the prediction is calculated and indicated. \\ \hline

Prototype explanation~\citep{10.5555/3454287.3455088} & The location of the important features is explicitly identified from the input. & Features are described as the similar examples of localized feature in the training data. & The importance of the feature to the prediction is indicated. \\ \hline

Counterfactual explanation~\citep{pmlr-v97-goyal19a} & The locations of two contrasting features are explicitly identified from the input. & Two contrasting features can be represented in different formats, depending on the input format and the XAI technique used. & Two contrasting features and their counterfactual outcomes are presented to show how changes in features lead to changes in predictions.
\\ \hline

Rule-based explanation~\citep{Ribeiro} &  Features are either directly selected from the input, or transformed into format that is interpretable to humans, depending on the input format and the XAI technique used. & Features can be represented in different formats, depending on the input format and the XAI technique used. 
&Logical rules of the condition of features is indicated. \\
         \bottomrule
    \end{tabular}
    \label{tab:dissect_form}
\end{table}

We show two examples of using the structure of AI explanation to heuristically analyze and understand if an explanation form can be understandable and support users' successive inferential reasoning when interpreting an AI explanation. 

\noindent \textbf{Example 1. Analyzing understandability of AI explanations}

We use the structure of AI explanation to analyze the common explanation forms, as shown in \cref{tab:dissect_form}. 
All the listed common explanation forms contain the essential information to infer from and construct the three propositions in a syllogism. The perspective of the explanation structure can also help us to propose new explanation forms that can better fulfill the structure of explanation. 

\begin{figure}
    \centering
    \includegraphics[width=0.9\linewidth]{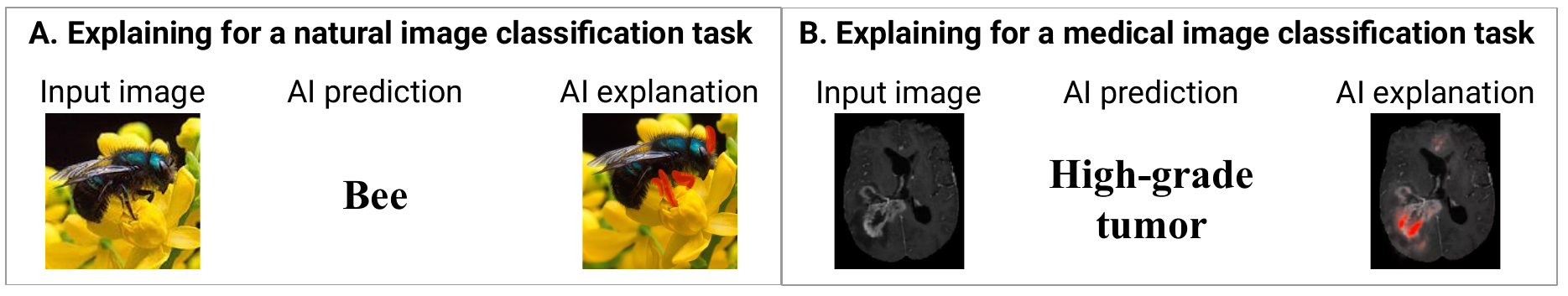}
    \caption[A saliency map explanation]{A saliency map explanation uses a colored mask (in red) to highlight the important image pixels for the AI model's prediction.}
    \label{fig:feature_attr}
\end{figure}

Having essential information that can form the basic structure of explanation is only a necessary condition for understandability. Next, we show two contrasting cases (\cref{fig:feature_attr}) and use the structure of explanation to analyze why one is understandable but the other isn't. 

The structure of explanation can explain why the saliency map explanation---one of the most commonly used explanation form in image recognition task---is understandable in natural image recognition tasks but not in medical image recognition tasks (\cref{fig:feature_attr}). Two user studies with doctors have shown that doctors did not fully interpret the meaning of a saliency map (see~\citep{JIN2023102684}, \citep{EVANS2022281}, \citep{Ghassemi2021}, a detailed presentation can be found in~\cite{jin_making_2025} Case 2). As shown in~\cref{fig:feature_attr} A and B, for the two natural and medical image recognition tasks, although both saliency maps can identify the important image pixels from the input images (proposition~\Circled{1}), and indicate their importance to the prediction (proposition~\Circled{3}), the image features are easy to recognize and describe on the natural image, but more ambiguous to recognize and describe on the medical image (proposition~\Circled{2}). Because doctors cannot construct an intuitive judgment for proposition~\Circled{2}, their chain of reasoning is broken, the explanation did not achieve understandability. A corresponding fix for this problem can be to add additional description to the explanation form (such as examples or text description) to enhance the expressive power of the feature description in proposition~\Circled{2}. 

\noindent \textbf{Example 2. Analayzing if a XAI technique is truely interpretable and can support users' reasoning}

To support users' successive inferential reasoning when interpreting an AI explanation, the structure of AI explanation requires that the full inferential process from input $X$ to output $Y$ should be interpretable, rather than merely showing the important features $A$ as evidence for the output $Y$. This places new design requirements for XAI techniques to be interpretable or explainable. 

For example, some XAI techniques may claim themselves to be ``interpretable'' by showing important features $A$; however, $A$ is the output from a model branch that is parallal to the branch of the output $Y$ (see~\cite{10.1007/978-3-031-43895-0_41} for an example). In this model architecture design, 
the output $Y$ cannot be fully explained by $A$, 
and $A$ and $Y$ exhibit a correlation rather than a causal relationship. 
Presenting such AI explanations to users can mislead users into assuming by default that the explanation can fully account for the prediction.

In addition, if a non-linear, uninterpretable computational process (such as a two or more layers of fully connected neural network) is involved in proposition \Circled{3}, it cannot fully support users' reasoning from important features $A$ to output $Y$, and the XAI technique is not interpretable. 

It should be noted that the aforementioned counterexamples of failed interpretability are defects due to a lack of user-centered considerations in XAI design; they cannot be attributed to the intrinsic shortcomings of AI or XAI techniques, nor to the goal of achieving task performance at the sacrifice of certain amount of interpretability.
This corresponds to~\ref{p:tradeoff}, which rejects the trade-off framing between explainability and performance as an excuse to forgo the further pursuit of interpretability for end users.

\subsection{XAI Evaluation}\label{sec:eval}

XAI evaluation includes two general aspects of efficacy and limitation analysis that systematically assess the positive and negative aspects of an XAI technique. \cref{sec:truthfulness} and \cref{sec:purpose} are on efficacy evaluation, and \cref{sec:limitation} is on limitation analysis.

If the XAI design regularizes the explanation \textit{form} to align with human reasoning, then the XAI efficacy evaluation further sets objectives to align the explanation \textit{content} with key properties and assumptions in human explanation. Based on the basic properties of XAI \ref{p:check}, \ref{p:user}, and \ref{p:limit}, we identify the following two assumptions in human explanation to guide XAI technical evaluation on efficacy.
The two assumptions set up basic functionality requirements of explainability~\cite{raji_fallacy_2022} prior to any other specific requirements for XAI techniques. 

\subsubsection{Truthfulness is the primary evaluation objective for XAI}\label{sec:truthfulness}

As \ref{c:design} states, claiming a piece of information as an explanation based on its design specifications or theoretical guarantees is invalid. To establish a piece of information as an explanation, the information should be related to the decision-maker's decision process, which is stated in Assumption 2. 

\noindent \textbf{Assumption 2: Basic property of explanation.} \textit{Explanation is associated with the key rationales and/or evidence used in the explainer's decision process.}

The corresponding XAI evaluation criterion associated with Assumption 2 is called truthfulness or faithfulness in the XAI literature, which measures how truthfully the explanation reflects the model prediction process~\cite{jacovi-goldberg-2020-towards}. Because of the primary role of truthfulness in establishing a piece of information as an explanation, the truthfulness criterion should be the first and foremost objective for XAI techniques to achieve and evaluate.

Regarding the operationalization of this evaluation criterion, truthfulness is notoriously challenging to evaluate, because the ground truth of the true prediction process is unknown for black-box or complex models. Existing methods, such as feature removal or addition~\citep{subhash2022what} or evaluation using synthetic model or data~\citep{han_which_2022}, are approximation methods. Considering the fact that many deep learning-based models are complex systems~\citep{thurner_introduction_2018,CilliersPaul2016Cc} and thus cannot be fully (i.e., faithfully) represented by another model (\ref{b:nowhere}), the truthfulness level of an XAI technique that explains a complex predictive model can at best achieve a satisfactory level, but may not be 100\% faithful (also see \cite{rudin_stop_2019} and ``Chapter 33.2.3 Post-hoc or joint training: the explanation gives a partial view of the model'' in~\citep{probablistic_ch33interpretability}). This intrinsic limit of the truthfulness evaluation should be acknowledged in the limitation analysis of XAI evaluation (\cref{sec:limitation}). Like human explanation\footnote{Human explanation cannot be 100\% faithfully to the underlying judgment process either, because, as the argumentative theory states, human reasoning is grounded in intuitive inference that are uninterpretable to ourselves~\citep{mercier_why_2011, mercier_enigma_2019}.}, an XAI technique can only capture certain aspects of the complex phenomenon of the prediction process. This is related to the ``Rashomon effect'' in the XAI literature~\citep{breiman_statistical_2001,pmlr-v235-rudin24a, rudin_interpretable_2022}, and it leaves room for XAI techniques to be specialized in other particular goals after achieving a satisfactory degree of truthfulness, as detailed in \cref{sec:purpose}. 

A prior research also points out that truthfulness can only be conducted computationally, as humans do not have access to the AI prediction process~\citep{jacovi-goldberg-2020-towards}; it also underlines that we cannot assume that the intrinsically interpretable models fulfill truthfulness by design, and as post-hoc XAI methods, interpretable models should also undergo truthfulness tests~\citep{jacovi-goldberg-2020-towards}.

\subsubsection{Users' intended purposes are the secondary evaluation objective for XAI}\label{sec:purpose}

As we discussed in~\cref{sec:truthfulness}, after an XAI technique reached a satisfactory degree of truthfulness, to make the XAI more specific for the target explanatory task, it can be designed, optimized, and evaluated for additional  objectives~\citep{nauta_anecdotal_2023,subhash2022what,sokol_explainability_2020}. Choosing which  objectives to achieve in the next step and omitting which objectives depend on the target users and applications and, ultimately, are related to the implicit values and perspectives encoded in XAI development (\cref{tab:compare_assumption}). As prior research has shown, even if targeted for the same objective of achieving trustworthiness, XAI encoded with different values and perspectives from technical sectors vs. end users can lead to distinct evaluation methods and outcomes of manipulating vs. empowering users~\citep{jin_stop_2024}. This indicates that values and perspectives can explicitly and implicitly shape technical choices and decisions in XAI, and we should be critical about the underlying values and assumptions and their corresponding rationales to ensure that the XAI is developed responsibly. 

The RX framework follows the values and assumptions in~\ref{p:check} and~\ref{p:user} that aim to empower users to use XAI to check and balance power of the technical sector~\citep{jin_making_2025} and to achieve users' intended purposes when requesting an AI explanation~\citep{jin2021euca}. This perspective also aligns with the primary function of explanation that ``reasons are primarily for social consumption.''~\citep{mercier_enigma_2019}

Regarding users' specific purposes, a prior work summarizes that users mainly request AI explanations to verify AI predictions, calibrate their trust, resolve disagreements, detect bias, and discover new information and knowledge~\cite{jin2021euca}. 
To achieve these purposes, users need to interpret the AI explanation (thus Assumption 1 Understandability is a prerequisite), and compare the explanation with their prior knowledge on the given task to judge if their purposes are met. By doing so, users assume that the content and quality of the explanation are associated with their intended inquiry for the explanation. This leads to the identification of Assumption 3 in human explanation that states the valid relationship between the explanation content and its targeted utility:

\noindent \textbf{Assumption 3: Intended purposes of explanation.} \textit{The content and quality of explanation (i.e., its associated rationale and evidence) are validly associated with the quality of decision.}

\begin{figure}
    \centering
    \includegraphics[width=0.5\linewidth]{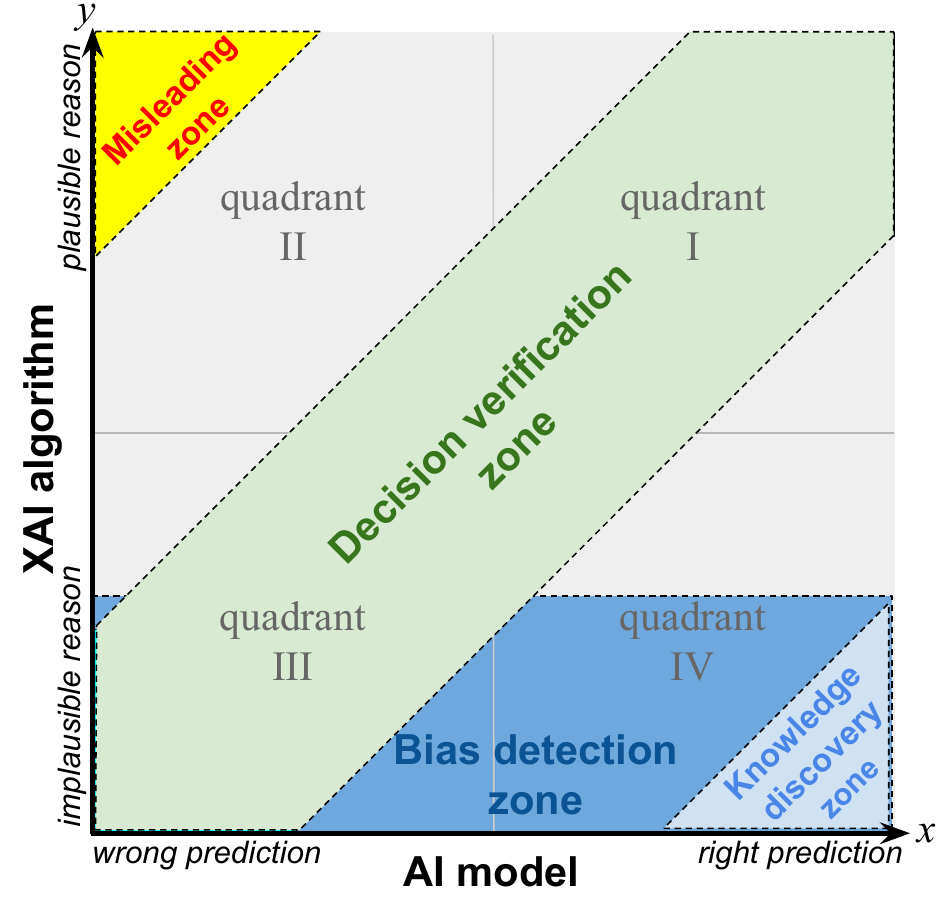}
    \caption[The conceptual 2D diagram of AI prediction correctness and plausibility]{The conceptual 2D distribution diagram of AI explanations from an XAI technique regarding the probability of AI decision correctness ($x$ axis) and the degree of explanation plausibility ($y$ axis). 
    }
    \label{fig:zone_framework}
\end{figure}

Assumption 3 suggests that the XAI evaluation should assess whether human judgment of the content and quality of AI explanation can be indicative for users to achieve their intended purposes of checking an AI explanation. The relationship between XAI explanation quality and AI prediction quality, and their corresponding intended purposes of using AI explanation, are visualized in \cref{fig:zone_framework}. 

Assumption 3 is the basis of argumentation and logic, where the truthfulness of a conclusion is determined by the strength of its supporting evidence, premises, and arguments~\cite{Introduction_to_Logic, mercier_enigma_2019}. According to the definition of validity in deductive logic\footnote{The definition of validity in logic is: ``A deductive argument is valid when, if its premises are true, its conclusion must be true.''~\cite{Introduction_to_Logic}}, there are three possible combinations that precondition a valid relationship between rationale/evidence and decision, as visualized in the three quadrants I, II, and IV in~\cref{fig:zone_framework}: a right conclusion with plausible reasons (quadrant I), a wrong conclusion with implausible reasons (quadrant III), and a right conclusion with implausible reasons (quadrant IV). The combination of a \textit{wrong} conclusion with \textit{plausible} reasons (quadrant II) is always logically invalid according to the definition of validity in logic~\cite{Introduction_to_Logic}, which is named as \textit{misleading explanations} in the context of XAI and should be minimized to avoid being logically invalid and being misleading to users~\citep{jin_stop_2024}. \cref{fig:zone_framework} also indicates that different zones (i.e., different valid relationships between explanation and prediction) can correspond to users' different intended purposes: 
\begin{enumerate}
    \item \textbf{Decision verification, trust calibration, and complementary performance}: If an XAI technique is designed and/or optimized to associate plausible explanations with right predictions and vice versa, making the distribution of AI explanations from an XAI technique reside within the decision verification zone (quadrants I and III in~\cref{fig:zone_framework}), then the XAI technique can enable users to calibrate their trust and verify the decision quality of AI by judging the plausibility of AI explanation. 
    \item \textbf{Bias detection}: If an XAI technique is designed and/or optimized to associate implausible explanations with potential biases in the AI model prediction process (regardless of the prediction correctness), then the XAI can enable users to detect biases in the AI model. 
    \item \textbf{New knowledge discovery}: If an XAI technique is designed and/or optimized to associate implausible explanations/evidence with correct predictions, then the XAI can enable users to discover new knowledge from the AI model. 
\end{enumerate}

By optimizing and evaluating XAI techniques for the above intended purposes, it also in certain ways reduces the likelihood of misleading explanations, which can be visualized in~\cref{fig:zone_framework} that the optimization and evaluation of XAI towards the decision verification, bias detection, or knowledge discovery zones all reduce the likelihood of being close to the misleading zone. 
In scenarios where an XAI technique does not have specific users' purposes (yet),
it can be optimized and evaluated solely to minimize the likelihood of misleading explanations. 

To operationalize the utility of XAI to users to fulfill their intended purposes, a user study assessment with target users on the target task is the gold standard of evaluation, as users' qualitative or quantitative feedback on the AI explanation is the ground truth~\citep{doshi2017towards,probablistic_ch33interpretability}. Since the study involves human subjects, it should obtain approval from the Research Ethics Board (REB). The limitations of approximations to the gold standard to mimic real users or real tasks (such as using lay persons or a simplified setting of the task) should be clearly declared. The design and procedure of a human subject study should be clearly described for research transparency, reproducibility, and for identifying any approximations and limitations in the study setting.

Computational evaluation can also be a useful approximation to the gold standard method. To do so, we need to quantify the two variables and their relationship in Assumption 3, as detailed below:
\begin{enumerate}
    \item \textbf{The content and quality of AI explanation}: This is the independent variable. It can be approximated by the plausibility metric that quantifies how plausible the explanation is to humans based on human knowledge\footnote{It should be noted that although being intuitive, plausibility cannot be used as an XAI criterion to optimize or evaluate XAI techniques, which will lead to unscientific and unethical outcomes~\citep{jin_stop_2024}.
    }~\citep{jin_stop_2024}, and there are many datasets that contain human knowledge to compare with AI explanation and quantify plausibility~\citep{10.1145/3397481.3450689,10.1145/3359158,deyoung-etal-2020-eraser, lertvittayakumjorn-toni-2019-human}. 
    \item \textbf{The prediction quality of the AI model}: This is the dependent variable, and it can be quantified by comparing AI prediction with the ground truth label of the task. 
    \item \textbf{The valid relationship between the quality of explanation and the quality of decision}: This is mainly used for the assessment of the utilities for decision verification and knowledge discovery. Depending on the type of relationship, the association can be tested and quantified using corresponding statistical tests. 
\end{enumerate}

The above discussion sketches the basic framework of the assessment method. In XAI technical practice, there are specific metrics, such as information plausibility to assess the utility of XAI for decision verification~\citep{JIN2023102684}, and the known spurious signal detection measure (K-SSD), cause-for-concern measure (CCM), and false alarm measure (FAM) to assess the utility of XAI for bias detection~\citep{adebayo2022post,10.1007/978-3-031-43895-0_40}. 

\subsubsection{Limitation analysis is as important as efficacy evaluation}\label{sec:limitation}

The evaluation aspects in~\cref{sec:truthfulness} and \cref{sec:purpose} assess the efficacy or positive performance of an XAI technique. In addition to efficacy, in the RX framework, we argue that limitation analysis of an XAI technique and its AI system as a whole should be as important as, if not more important than, the efficacy evaluation. Limitation analysis is to conduct thorough assessments to understand and assess the scopes, limitations, weaknesses, failure modes, harms, and risks of XAI techniques~\cite{jin_making_2025,jin_ai_2025,burnell_rethink_2023,pmlr-v235-karl24a}. Based on~\ref{p:limit}, because XAI techniques and their coupled AI systems have bounded functionalities, which may or may not be overcome by technical advances, the responsible development of XAI should thoroughly understand and assess the strengths and limitations. By revealing the weaknesses of an XAI technique and its coupled AI system, limitation analysis aligns with the scientific spirit that science progresses by constantly questioning itself and correcting its mistakes. It can also improve the grounding of XAI techniques in real world applications by gaining a deeper understanding of the gaps and limits between abstract modeling and the concrete real world~\citep{jin_ai_2025,pmlr-v235-rolnick24a,frank_blind_2024}.

In the current evaluation paradigm of XAI, limitation analysis has not been paid as much attention as the evaluation of algorithmic efficacy. It is often regarded as a necessary but minor reporting aspect, with the negative aspects of algorithms only getting declared or acknowledged but not being systematically studied and assessed. Given that an AI/XAI system is often motivated to overcome human errors and weaknesses~\citep{Lysen_2023}, this downplaying of AI/XAI weaknesses and emphasis on human flaws is a form of epistemic injustice in \ref{b: epistemic_injust} that implicitly assumes humans are cognitively inferior to algorithms. In contrast, other more mature disciplines, such as engineering and medicine, have established standards to ensure that the evaluation of the negative impacts, such as side effects and safety, is prioritized over the evaluation of the positive impact on efficacy. For example, in clinical trials, a medication needs to pass assessment on side effects in phase 1 so that it can be eligible for more advanced phases to further test efficacy and monitor side effects~\citep{muglia_phase_1998}. This inspires the technical community to make structural changes, which could include setting up technical and reporting standards for systematic limitation analysis\footnote{Some initiatives in recent years in the technical community include: the submission for the Conference on Neural Information Processing Systems (NeurIPS) has included limitation claims in the mandatory ``NeurIPS Paper Checklist''; the submission for the Association for Computational Linguistics (ACL) conference has a required section on ``Limitations'' with unlimited pages to report limitations.}, encouraging the publication of negative results~\citep{pmlr-v235-karl24a}, and adjusting the current incentive system related to publication and career advancements to encourage the research agenda for responsibility and scientific rigor, rather than merely for surpassing positive performance. 

In the RX framework, we propose three aspects of limitation analysis of XAI techniques:
\begin{enumerate}[label=\textbf{L\arabic*.}, wide, labelindent=\parindent, listparindent=\parindent, labelwidth=0pt, itemindent=!]
    \item \textbf{Assessing the scope, limitations, weaknesses, failure modes, negative impacts, and risks of the XAI technique and its coupled AI system quantitatively and/or qualitatively}: 

This is the main part of limitation analysis to systematically study the weaknesses of an XAI technique. To do so, we need to first establish methods for the systematic assessment. In~\cref{sec:purpose}, we mention a weakness of XAI: XAI can generate misleading explanations that explain wrong predictions with plausible rationales~\citep{jin_stop_2024}. XAI evaluation should assess and control the probability of misleading explanations under a certain threshold for the AI/XAI system on the given task. 

In addition to the aspect on misleading explanation, other weaknesses that need systematic assessment can include: 
\begin{itemize}
    \item identifying and assessing the truthfulness gap and translation gap in deep-learning based interpreble models\footnote{Based on the structure of AI explanation in~\cref{fig:form}, the truthfulness gap refers to the unexplained potions in the model prediction process from input $X$ to important features $A$ to output $Y$; the translation gap refers to the gap in the translation between different feature representation forms, e.g., the conversion from numerical feature vectors in the latent space to human-interpretable image feature patches in~\cite{10.5555/3454287.3455088}.}; 
    \item safety and security of explanation on sensitive data (such as patient's data); \item biases in AI explanation; 
    \item computational, energy, and water resources consumed in the development (prototyping, training, etc)~\citep{JMLR:v21:20-312,li_making_2023}; 
    \item computational time and efficiency at inference time for time-sensitive tasks~\citep{JIN2023102684}; 
    \item practical challenges in the development, such as difficulty in training and convergence~\citep{willard_this_2024}.
\end{itemize}
Future investigations are needed to develop methods to identify and assess various aspects of the limitations and weaknesses of XAI.    

    \item \textbf{Disclosing technique-specific limitations of the XAI technique and its evaluation methods}:

    This is the common limitation declaration in the current XAI practice that states the assumptions and limitations in the design considerations of an XAI technique, such as an XAI technique by design assumes that features do not interact. In addition to it, the evaluation methods also have assumptions and limitations that should be explicitly declared. For example, as we mentioned in~\cref{sec:purpose}, using computational methods, lay persons, or crowdsourced workers to assess the utility of XAI is  an approximation to the gold standard of evaluation, which should be declared as a limitation of the evaluation method, and further assessment using the gold standard is needed to provide a higher level of evidence.
    
    \item \textbf{Disclosing the intrinsic limits of the XAI technique and its evaluation methods}: 

    We differentiate this aspect from the previous technique-specific limitations L2, because technique-specific limitations may be mitigated by further technical advances, whereas intrinsic limits cannot be overcome as technique progresses. Disclosing the intrinsic limits is important, because otherwise, it is easy to wrongly assume that all limitations of AI/XAI can eventually be overcome and AI/XAI will be cognitively superior to humans~\citep{jin_ai_2025}, which is a form of epistemic injustice (\ref{b: epistemic_injust}). As we mentioned in~\ref{p:limit}, one intrinsic limit of XAI is that AI explanation is a mimicking of human explanatory behavior: AI explanation is not naturally equipped with key properties and assumptions of human explanation (such as Assumptions 1-3), and has to be explicitly designed and optimized to be so. The hand-crafted design and optimization can never be a true explanation per se in the human sense. There will always be some properties and assumptions of human explanation in the given context that are not crafted in XAI techniques. Thus, AI explanations are not expected to behave exactly the same way as human explanations, and they can intrinsically contain errors and mistakes due to their hand-crafted nature---errors that may appear unusual from the perspective of human explanations.
    Future investigation is needed to identify other intrinsic limits of XAI techniques. 
    
    In addition to the disclosure of the intrinsic limits of XAI techniques, the intrinsic limits of the evaluation method should also be disclosed. For example, in~\cref{sec:truthfulness}, we mention that for complex AI models, truthfulness evaluation has the intrinsic limit that it can only approximate, but not fully access, the underlying prediction process.
\end{enumerate}

\section{Limitations of the RX framework}\label{app:limit_RX}

The scope of the RX framework is on model interpretability. The XAI design in the RX framework assumes that the input data format is interpretable, such as texts, images, tabular data. Future work can extend the RX framework to guide the responsible development of XAI on uninterpretable data.  

The scope of the RX framework is limited to its general framing of the explainability problem. It lacks domain- and task-specific details, and does not cover all issues of explainability. We encourage future work to extend the justice-oriented and user-centered aspects of the RX framework to various application domains and explainability tasks.

The XAI design (such as the structure of AI explanation in~\cref{fig:form}) and evaluation (such as~\cref{fig:zone_framework}) in the RX framework assume that the AI explanation is to explain a prediction, suggestion, decision, conclusion, or action. This framework may not be applicable to scenarios where the AI explanation is not potentially associated with a prediction, suggestion, decision, conclusion, or action.

Our assertions on the intrinsic limit of truthfulness evaluation and ``after truthfulness achieves a satisfactory level other functionalities can be optimized for XAI'' are derived from the foundational assumptions, and lack theoretical proof and empirical evidence. Future investigations are needed to verify the assertion and to understand the detailed conditions for the intrinsic limit to hold.

We acknowledge that our RX framework does not represent a holistic view of other possible practices of XAI design and evaluation. The framework is based on particular values, worldviews, and assumptions in~\cref{sec:foundation}. With other sets of assumptions on ethics and responsibility, it is possible to propose other XAI frameworks. As with existing frameworks, each framework is guided by certain foundational values and assumptions, and we explicitly list them to make the construction process of the framework transparent.

\section{Conclusion}

In this work, we provide the RX framework to support the responsible development of XAI techniques for scientific rigor and justice, especially for the benefits and interests of the less powerfu communities. 
Our ongoing future work includes the application of the RX framework in the technical development of XAI for medical image analysis, and we encourage XAI researchers and practitioners to iterate and adapt the RX framework for their own applications and tasks. 
As \ref{b:coproduce} Co-production suggests, the effective implementation of explainability and the RX framework requires not only individual researchers' and practitioners' efforts and responsibility; most importantly, it requires the technical community to have institutional and structural changes to enable these proposed just and responsible practices can receive broad discussions to establish new technical practice standards in the XAI field.

\appendix
\part*{Appendix}
\section{Pursuing responsible XAI is a political action: Understanding the roots and their  mechanisms}\label{sec:diagnose}

\subsection{The root cause: overwhelmed power from the for-profit sector}
A prior work presents and analyzes the phenomena of challenges C1-C4 (\cref{sec:intro}) in XAI utilizing knowledge from science, technology, and society (STS), relational ethics~\cite{BIRHANE2021100205}, feminist epistemology and philosophy of science~\cite{crasnow_feminist_2024,hancox-li_epistemic_2021}, and identifies that the unjust power in the sociotechnical system where the AI community resides may interfere with the ethical and responsible agenda of XAI~\cite{jin_making_2025}. They suggest that the structural power dysfunction and imbalance between the ethical/social/public sphere and the for-profit/private sector is a possible root cause that explains the above phenomena.
Scholars have shown that power and political factors have profoundly shaped the development of AI technologies~\cite{Ali_Dick_Dillon_Jones_Penn_Staley_2023,schaakeTechCoupHow2024,katzArtificialWhitenessPolitics2020, birhane_values_2022,young_confronting_2022,ahmed_growing_2023,benderAIConHow2025,burrell_automated_2024,Penn_2023,cave_problem_2020}, and underscored the lenses of power and systems of oppression in AI ethical analysis. Understanding the role of power in AI can help us to release the practical and emancipatory potential of AI ethics~\citep{zheng_human---loop_2024,waelen_why_2022, boenig-liptsin_data_2022,burrell_automated_2024,birhane_forgotten_2022,kalluri_dont_2020}. It can also help to prevent AI ethics from being toothless~\citep{resseguier_ai_2020,munn_uselessness_2022,greene_better_2019,stark_data_2019}, becoming ethics washing, and being a way to escape regulation for large technology companies~\citep{wagner_ethics_2019,Ochigame2022,wigginsHowDataHappened2023}. 
Once the perspective of power is introduced in XAI, it is not difficult to understand why the operationalization of explainability faces significant challenges (C1-C4): XAI's original role is to act adversarially---like an auditor or a doctor---to make potential flaws in AI transparent and hold technical developers of the AI system accountable. This role can countervail and shift the dominant power in the AI technical development agendas from serving the private interests to serving the users/social/public interests. The ineffective operationalization of the role of XAI indicates that the current dominant power overwhelms the societal power of AI ethics. 
This indicates that the genuine pursuit for responsible XAI requires us to not ignore the political- and power-sensitive nature of XAI, to equip XAI with its teeth for checks and balances in the power dynamics, and furthermore, to build collective power among the technical community, the stakeholders, the public and society to counteract the unjust power. 

\subsection{The mechanism: power influences assumptions, values, and worldviews underpinning XAI}\label{sec:mechanism}

One mechanism for power to take effect is by influencing the underlying values, assumptions, and worldviews in technical research and development agendas, professional standards, incentives (such as fundings, publications, career advancements, etc.), common practices, and evaluation criteria~\citep{jin_making_2025,jin_ai_2025}. 
\citet{birhane_values_2022} analyze the values encoded in 100 highly cited ML research papers, and identify that the top values in AI research---Performance,
Generalization, Quantitative evidence, Efficiency, Building on past
work, and Novelty---``are currently defined and operationalized in ways that centralize power,'' are find ``close ties between these highly cited papers and tech companies and elite universities.''
By analyzing four cases of the ineffective implementation of explainability in the scope, design, evaluation, and objective of XAI, \citet{jin_making_2025} further detail the ways that power functions to encode these dominant values, assumptions, and worldviews in XAI. 
The prior research indicates that the responsible XAI agenda should be critical about the taken-for-granted values and assumptions in technical practices, because any uncritical adoption of the existing common practices, which cannot rule out the possibility of being shaped by the dominant power, can intensify power imbalance. We borrow insights from previous work and take a critical technical practice approach~\citep{agre2014toward} in the development of the responsible XAI framework.

\section{The foundational values and assumptions underpinning the RX framework}\label{sec:foundation}
\begin{longtable}[H]{>{\raggedright\arraybackslash}p{0.2\linewidth}>{\raggedright\arraybackslash}p{0.35\linewidth}>{\raggedright\arraybackslash}p{0.35\linewidth}}
    \caption[The mainstream values, worldview, and foundational assumptions in the technical community vs. ours]{The mainstream values, worldview, and foundational assumptions in the technical community vs. ours.
    } \label{tab:compare_assumption}\\
    \toprule
& \textbf{Mainstream worldview in the technical community} & \textbf{Our worldview} \\
\endfirsthead
\endhead
\hline
\textbf{Core worldview} & Theories and computational models can fully represent and transcend the real-world complex phenomena via reduction and abstraction. & The complex real-world phenomena are irreducible, incompressible, and cannot be fully represented by theories and computational models. \\
\hline
\textbf{Core values}& Performance, efficiency, innovation, competition, novelty, static, rule, control, prediction, certainty~\cite{birhane_values_2022}. & Ethics, justice, relationship, care, collaboration, dynamic, fluidity, vagueness, uncertainty~\cite{BIRHANE2021100205}. \\ \hline 
\textbf{Assumptions of technical development} & Technical development happens in a highly abstracted setting. It is usually determined by its intrinsic, deterministic agenda and is seldom influenced by social and political factors. Technology is apolitical and value-neutral. & Technology is value laden, shaped by social, political, and power structures, and in turn shapes society~\cite{boenig-liptsin_data_2022}. \\ \hline
\textbf{Assumptions of knowledge} & 
 $\bullet$ There exists a perfect state of knowledge of all knowing~\cite{frank_blind_2024}. & $\bullet$ Knowing is always partial and situated. There does not and will not exist a perfect state of knowledge or knower~\cite{haraway_situated_1988,crasnow_feminist_2024}. \\
 & 
$\bullet$ Humans or some group of humans are flawed knowers and reasoners, which can be transcended by some other groups of humans and/or computational models. & $\bullet$ The imperfect state of knowledge or knower cannot be transcended to achieve perfection. Knowing can always be improved by incorporating more perspectives from people who are differently situated socially~\cite{haraway_situated_1988}. \\ \hline
\textbf{Assumptions of reasoning} & 
\textbf{Individualistic view}

$\bullet$ The malfunction of human reasoning is mainly due to deficits in an individual's reasoning capabilities. & \textbf{Systemic view} 

$\bullet$ The malfunction of human reasoning is mainly due to the contaminated epistemic environment or lack of support for reasoning to function in its optimal situation~\citep{mercier_not_2020,levy_bad_2021}.\\
& $\bullet$ Reasoning is mainly an individual competence, i.e, the solitary genius assumption~\cite{matthewman_technology_2011}. The main function of reasoning that makes reasoning evolutionarily advantageous is to improve personal knowledge and decisions~\citep{mercier_why_2011}. & $\bullet$ Reasoning is mainly a social competence. The main function of reasoning that makes it evolutionarily advantageous is argumentative in social interaction to improve collective knowledge and decisions~\citep{mercier_enigma_2019,mercier_why_2011}.
\\ 
\hline
\textbf{Assumptions of AI explanation} & Developing XAI from technical sector's perspective: AI explanation is to persuade users and increase users' trust in AI. & Developing XAI from users' perspective: AI explanation is to enable users' critical assessment of the rationales for AI predictions and calibrate users' trust in AI.\\ 
\bottomrule
\end{longtable}
As stated in~\cref{sec:mechanism}, a critical examination of the existing values and assumptions encoded in AI practices is needed to avoid uncritically adopting the potentially unethical practices and intensifying power imbalance. Previous work has conducted a critical examination of the mainstream imagination and vision in AI development, and find that its underpinning assumptions, which seem to be ethical or value-neutral, can actually cause harms~\cite{jin_ai_2025}. The mainstream imagination assumes that: the capability of AI is unbounded; AI is for human replacement; AI can improve productivity and performance; and harms of AI are largely caused by malicious actors. To reduce harms caused by the mainstream imagination, they provided an alternative imagination called ``AI for just work'' based on the prosperity of the planet and society, especially the marginalized communities~\cite{jin_ai_2025}. The comparison of the two set of assumptions is in~\cref{tab:compare_assumption}. Our work uses the set of assumptions outlined in the ``AI for just work'' imagination~\citep{jin_ai_2025} 
as the foundational values and assumptions of the RX framework, as detailed in Box~\ref{box:assumption}. These values and assumptions also align with data science practices that address justice and structural inequality by centering marginalized communities, such as design justice~\citep{costanza-chock_design_2020} and data feminism~\citep{dignazioDataFeminism2020}.

\begin{mdframed}
  \captionof{myBox}{The foundational values and assumptions for the responsible XAI framework. 
  }\label{box:assumption}
\noindent 
 \textbf{Foundational assumptions (F):}
\begin{enumerate}[label=\textbf{F\arabic*}]

    \item \label{b:coproduce}\textbf{Co-production.} \textit{Technology and society co-produce each other. }
    
    Technology ``shapes and is shaped by the social world''~\citep{boenig-liptsin_data_2022}. Technology cannot be isolated and abstracted from the social conditions and relations that underpin it~\citep{BIRHANE2021100205,matthewman_technology_2011}. This is the sociotechnical lens to understand the role of technology~\citep{boenig-liptsin_data_2022}.
    \begin{enumerate}[label=\textbf{F\arabic{enumi}.\arabic*}]
        \item \label{b:soutionism}\textbf{Avoiding techno-solutionism.} \textit{Ethical issues may not be solved by technical solutions alone. }

        According to \ref{b:coproduce}, because ethical issues in technology are the co-production of technological and social factors, tackling the technological factor alone may not be able to solve problems at their roots.
    \end{enumerate}
\item \label{b:situated}\textbf{Situated knowledge.} \textit{Knowledge, including science and technology, has fundamental dependence on concrete lived experience.}

Because knowledge is grounded in and cannot be isolated from the concrete experience of the embodied and relational knowers who are socially located, knowledge always comes with a partial perspective of its knowers, which means knowledge is situated~\citep{crasnow_what_2024,haraway_situated_1988,CilliersPaul2016Cc}. 

   \begin{enumerate}[label=\textbf{F\arabic{enumi}.\arabic*}]
   \item \label{b:nowhere}\textbf{Limited representation.} \textit{Knowledge, including science and technology, cannot fully represent the complex phenomenon of interest.}

   According to \ref{b:situated}, because all knowledge has a partial perspective, knowledge cannot grant us ``a window onto a disembodied, God's-eye perspective''~\citep{frank_blind_2024} that can fully represent the complex phenomenon of interest.
    \item \label{b:value}\textbf{Value laden.} \textit{Knowledge, including science and technology, is value-laden.}

    Because knowledge is dependent on a particular perspective of its knowers (according to \ref{b:situated}), and knowers are socially located, the interests and values of knowers influence the process of knowing, and knowledge is neither value-free nor apolitical~\citep{crasnow_what_2024,verbeekMoralizingTechnologyUnderstanding2011a,chin-yee_three_2019}. 
    
    \end{enumerate}
    \item\label{b:power} \textbf{Power structure.} \textit{Power structures in a sociotechnical system ``lay out paths of least resistance that shape how people participate'' regardless of the individual participant's character~\citep{johnsonForestTreesSociology2014}.}

    In a social system, power structure is the patterns and distributions of power, the ability to structure or alter the behavior of others~\citep{johnsonForestTreesSociology2014,boenig-liptsin_data_2022}. Social system is larger than a collection of individuals because the social system also contains complex interactions and relationships as outlined by the social structure. This indicates that ``people are not systems and systems are not people,'' and it is possible that a system participated by good people can produce bad consequences because of the bad structure that sets paths of least resistance for good people to participate~\citep{johnsonForestTreesSociology2014}.
        \item\label{b: epistemic_injust} \textbf{Epistemic injustice.} \textit{Epistemic injustice is the injustice ``when certain groups are systematically denied epistemic resources or are treated as non-epistemic agents (or less than fully human as knowers)''~\citep{crasnow_what_2024}.}

        Epistemic injustice occurs because knowers are socially located in the social system (\ref{b:situated}),  and when the social system has asymmetric power structures (\ref{b:power}), the oppressed group of knowers can be wronged in their capacity as knowers due to their disadvantaged location in the power structure. Epistemic injustice is harmful to both the oppressed group and the knowledge community as a whole.
\end{enumerate}
\end{mdframed}

\section{Designing XAI to promote collective cognition}\label{sec:argumentative_theory}
As we mentioned in \ref{p:user}, the design of XAI needs to identify and fulfill 1) the optimal epistemic environment and context to exercise human reasoning abilities, and 2) the essential properties and assumptions of human explanation. To do so, we refer to the argumentative theory of reasoning: it argues that the main function of human reasoning is argumentation, to exchange arguments that eventually makes collective knowledge and decisions more reliable and evolutionarily advantageous~\citep{mercier_why_2011,mercier_enigma_2019}. In this sense, XAI has the epistemic benefit of improving collective knowledge and decision-making of the human-machine cognitive assemblage\footnote{We use the term ``human-machine cognitive assemblage'' to describe the complex human-machine cognitive system. Unlike the term ``human-machine team'' in the XAI literature that implies the relationship between human and machine cognitive systems is fixed and static, we borrow the term ``cognitive assemblage'' from \citep{hayles_cognitive_2016} to indicate that such a relationship is dynamic, fluid, constantly interacting and evolving, and with blurred boundary.}~\citep{hayles_cognitive_2016} by promoting the exchange of arguments. Because ``reasoning is a mechanism that aims at convincing others in interactive contexts,'' the argumentative theory reveals ``a fundamental asymmetry in reasoning: that reasoners are biased and lazy when they produce arguments, but objective and demanding when they evaluate others' arguments.''~\citep{MERCIER2016689} This indicates that the XAI design should support rather than suppress user's rationality and epistemic vigilance when evaluating AI explanations. The most important psychological mechanisms of epistemic vigilance include trust calibration and coherence checking~\citep{mercier_why_2011}. The argumentative theory implies that the incorporation of users' perspectives is necessary, as users are more vigilant to evaluate explanations than developers who produce explanations. 
For example, users can easily identify the flaw in XAI design of being not understandable that is hardly conceivable by XAI researchers and practitioners (see Case 2 in~\citep{jin_making_2025}). 

The argumentative theory also enables us to understand a basic property of human reasoning and explanation: it contrasts with the dominant view of reasoning---the dual process theory---that distinguishes between intuition (system 1, fast thinking) and reasoning (system 2, slow thinking)~\citep{kahnemanThinkingFastSlow2013}. Rather, the argumentative theory contends that ``all arguments must ultimately be grounded in intuitive judgments that given conclusions follow from given premises.'' In other words, ``arguments are the output of one mechanism of intuitive inference among many that delivers intuitions about premise-conclusion relationships.''~\citep{mercier_why_2011} Premises and conclusion are linked by ``a succession of intuitive inferential steps''~\citep{claidiere_argumentation_2017}. This indicates that for AI explanation to fulfill properties of human reasoning and to be understandable, XAI design should be able to construct arguments or explanations that provide users ``a succession of intuitive inferential steps'' from input to prediction. We make this a design assumption of XAI and expand it in the next subsection.

This unified view of intuition and reasoning from the argumentative theory also explains the seemingly contradictory facts that human minds are also black boxes, but humans can effectively explain to enhance collective cognition: while the operations of human intuitive inferential processes are unconscious, their output is to some degree conscious, and human reasoning and explanation are higher-order representations or metarepresentations of intuitive inference (i.e., ``having intuitions about our intuitions''~\citep{mercier_enigma_2019}). Although explanations can be rationalized and may not faithfully represent the intuitive inferential process in our mind, the capability of human reasoning and decision-making is evolved not as an individual process, but as a collective social process~\citep{mercier_why_2011}.  And the major function of explanation is to make ``commitment to accepting responsibility and to being guided in the future by the type of reasons we invoked to explain the past.''~\cite{mercier_enigma_2019}
Similarly, XAI is to enable technical sectors to take this accountability implied when providing an explanation.  
This repels the argument to reject XAI and use black-box AI instead due to the fact that human minds are also opaque and human explanations are often unable to make the mind process transparent~\citep{peters_explainable_2022,Ghassemi2021}.

\bibliographystyle{plain}
\bibliography{references,additional}

\end{document}